\documentclass[floatfix,twocolumn,preprintnumbers,amsmath,amssymb,prl,superscriptaddress]{revtex4} 
\usepackage{url}
\usepackage{graphicx}
\usepackage{dcolumn}
\usepackage{xspace}
\usepackage[T1]{fontenc}
\usepackage[utf8]{inputenc}
\usepackage{bm}
\usepackage{soul}
\usepackage{ulem}
\usepackage{xcolor}
\usepackage{lipsum}
\usepackage{hyperref}
\usepackage{cancel}

\newcommand{\snn}{\mbox{$\sqrt{s_{\rm NN}}$}\xspace}
\usepackage{makecell}

\newcommand{\KKp}{\mbox{$K^+$-$K^+$}\xspace}
\newcommand{\KKn}{\mbox{$K^0_S$-$K^0_S$}\xspace}
\newcommand{\ppp}{\mbox{$\pi^+$-$\pi^+$}\xspace}
\newcommand{\Rinv}{\mbox{$R_{\rm inv}$}\xspace}

\newcommand{\Kp}{\mbox{$K^+$}\xspace}
\newcommand{\Kn}{\mbox{$K^0_S$}\xspace}

\usepackage{color}
\usepackage{natbib}
\begin{document}
\raggedbottom
\title{Kaon Femtoscopy at High Baryon Density}

\affiliation{Tohoku U, Sendai, Miyagi 980-8578, Japan}
\affiliation{Department of Physics and Astrophysics, University of Delhi, Delhi 110007, India}
\affiliation{Academia Sinica, Nankang, 115}
\affiliation{Panchayat College (PC), Bargarh, affiliated with Sambalpur University (SU), Odisha 768028, India}
\affiliation{Abilene Christian University, Abilene, Texas   79699}
\affiliation{AGH University of Krakow, FPACS, Cracow 30-059, Poland}
\affiliation{Argonne National Laboratory, Argonne, Illinois 60439}
\affiliation{American University in Cairo, New Cairo 11835, Egypt}
\affiliation{Ball State University, Muncie, Indiana, 47306}
\affiliation{Brookhaven National Laboratory, Upton, New York 11973}
\affiliation{University of Calabria \& INFN-Cosenza, Rende 87036, Italy}
\affiliation{University of California, Berkeley, California 94720}
\affiliation{University of California, Davis, California 95616}
\affiliation{University of California, Los Angeles, California 90095}
\affiliation{University of California, Riverside, California 92521}
\affiliation{Central China Normal University, Wuhan, Hubei 430079 }
\affiliation{University of Illinois at Chicago, Chicago, Illinois 60607}
\affiliation{Chongqing University, Chongqing, 401331}
\affiliation{Creighton University, Omaha, Nebraska 68178}
\affiliation{Czech Technical University in Prague, FNSPE, Prague 115 19, Czech Republic}
\affiliation{Technische Universit\"at Darmstadt, Darmstadt 64289, Germany}
\affiliation{National Institute of Technology Durgapur, Durgapur 713209, India}
\affiliation{ELTE E\"otv\"os Lor\'and University, Budapest, Hungary H-1117}
\affiliation{Frankfurt Institute for Advanced Studies FIAS, Frankfurt 60438, Germany}
\affiliation{Fudan University, Shanghai, 200433 }
\affiliation{Guangxi Normal University, Guilin, 541004}
\affiliation{University of Heidelberg, Heidelberg 69120, Germany }
\affiliation{University of Houston, Houston, Texas 77204}
\affiliation{Huzhou University, Huzhou, Zhejiang  313000}
\affiliation{Indian Institute of Science Education and Research (IISER), Berhampur 760010 , India}
\affiliation{Indian Institute of Science Education and Research (IISER) Tirupati, Tirupati 517507, India}
\affiliation{Indian Institute Technology, Patna, Bihar 801106, India}
\affiliation{Indiana University, Bloomington, Indiana 47408}
\affiliation{Institute of Modern Physics, Chinese Academy of Sciences, Lanzhou, Gansu 730000 }
\affiliation{University of Jammu, Jammu 180001, India}
\affiliation{Kent State University, Kent, Ohio 44242}
\affiliation{University of Kentucky, Lexington, Kentucky 40506-0055}
\affiliation{Lanzhou University, Lanzhou, 730000}
\affiliation{Lawrence Berkeley National Laboratory, Berkeley, California 94720}
\affiliation{Lehigh University, Bethlehem, Pennsylvania 18015}
\affiliation{Lovely Professional University, Jalandhar - Delhi G.T. Road, Pagwara, Panjab, 144411, India}
\affiliation{Michigan State University, East Lansing, Michigan 48824}
\affiliation{National Institute of Science Education and Research, HBNI, Jatni 752050, India}
\affiliation{National Cheng Kung University, Tainan 70101 }
\affiliation{Nuclear Physics Institute of the CAS, Rez 250 68, Czech Republic}
\affiliation{The Ohio State University, Columbus, Ohio 43210}
\affiliation{Panjab University, Chandigarh 160014, India}
\affiliation{Purdue University, West Lafayette, Indiana 47907}
\affiliation{Rice University, Houston, Texas 77251}
\affiliation{Rutgers University, Piscataway, New Jersey 08854}
\affiliation{University of Science and Technology of China, Hefei, Anhui 230026}
\affiliation{South China Normal University, Guangzhou, Guangdong 510631}
\affiliation{Sejong University, Seoul, 05006, Korea, Republic Of}
\affiliation{Shandong University, Qingdao, Shandong 266237}
\affiliation{Shanghai Institute of Applied Physics, Chinese Academy of Sciences, Shanghai 201800}
\affiliation{Southern Connecticut State University, New Haven, Connecticut 06515}
\affiliation{State University of New York, Stony Brook, New York 11794}
\affiliation{Instituto de Alta Investigaci\'on, Universidad de Tarapac\'a, Arica 1000000, Chile}
\affiliation{Temple University, Philadelphia, Pennsylvania 19122}
\affiliation{Texas A\&M University, College Station, Texas 77843}
\affiliation{Texas Southern University, Houston, Texas, 77004}
\affiliation{University of Texas, Austin, Texas 78712}
\affiliation{Tsinghua University, Beijing 100084}
\affiliation{University of Tsukuba, Tsukuba, Ibaraki 305-8571, Japan}
\affiliation{University of Chinese Academy of Sciences, Beijing, 101408}
\affiliation{United States Naval Academy, Annapolis, Maryland 21402}
\affiliation{Valparaiso University, Valparaiso, Indiana 46383}
\affiliation{Variable Energy Cyclotron Centre, Kolkata 700064, India}
\affiliation{Warsaw University of Technology, Warsaw 00-661, Poland}
\affiliation{Wayne State University, Detroit, Michigan 48201}
\affiliation{Wuhan University of Science and Technology, Wuhan, Hubei 430065}
\affiliation{Yale University, New Haven, Connecticut 06520}

\author{B.~E.~Aboona}\affiliation{Texas A\&M University, College Station, Texas 77843}
\author{J.~Adam}\affiliation{Czech Technical University in Prague, FNSPE, Prague 115 19, Czech Republic}
\author{L.~Adamczyk}\affiliation{AGH University of Krakow, FPACS, Cracow 30-059, Poland}
\author{I.~Aggarwal}\affiliation{Panjab University, Chandigarh 160014, India}
\author{M.~M.~Aggarwal}\affiliation{Panjab University, Chandigarh 160014, India}
\author{Z.~Ahammed}\affiliation{Variable Energy Cyclotron Centre, Kolkata 700064, India}
\author{A.~K.~Alshammri}\affiliation{Kent State University, Kent, Ohio 44242}
\author{E.~C.~Aschenauer}\affiliation{Brookhaven National Laboratory, Upton, New York 11973}
\author{S.~Aslam}\affiliation{Fudan University, Shanghai, 200433 }
\author{J.~Atchison}\affiliation{Abilene Christian University, Abilene, Texas   79699}
% ...

\collaboration{STAR Collaboration}\noaffiliation


\setcounter{footnote}{0}
\begin{abstract}
Kaons, unlike pions, are less affected by contributions from resonance decays and have smaller hadronic cross-sections, providing a cleaner probe of the particle-emitting source. 
We present the first energy-dependent measurements of identical-kaon femtoscopic correlations in Au+Au collisions at \snn = 3.0, 3.2, 3.5, 3.9, and 4.5 GeV, obtained by the STAR experiment at RHIC. 
We perform a systematic analysis of one-dimensional kaon correlation functions (CF) and compare with those of pions.
The extracted radius parameter (\Rinv) and correlation strength ($\lambda$) are consistent between charged and neutral kaons within uncertainties, with only weak energy dependence. 
And, the $R_{\rm inv}$ values for both kaon species are smaller than those of pions, while their $\lambda$ values are larger. 
As a function of pair transverse mass, kaon source sizes show a deviation from those of pions, which may indicate incomplete thermalization between strange and light hadrons in these collisions. However, the deviation becomes smaller when the pion fit excludes the lowest-$m_{\rm T}$ point. Additionally, the $K^{0}\mbox{-}\bar{K}^{0}$ abundance asymmetry ($\epsilon$) tends to decrease with increasing collision energy, suggesting an important role for associated production at high baryon density.


\end{abstract}
\maketitle

\textit{Introduction} - Femtoscopic correlation is a powerful tool in heavy-ion collision studies, providing insights into the spatial and temporal properties of the hot, dense nuclear matter produced in such collisions \cite{Lisa:2005dd}. The correlation function (CF) of equal-mass pairs can be calculated in a reasonable approximation as ~\cite{Koonin:1977fh, Lednicky:1981su, lednicky_lyuboshitz_lyuboshitz_1998}:
\begin{equation}
    C(p_{1}, p_{2}) = \int S(\vec{r^\star})|\Psi(q_{\rm inv},\vec{r^\star})|^2 \, \mathrm{d}^3 \vec{r^\star},
\label{eq1}
\end{equation}
where $S(\vec{r}^{\star})$ is the particle emission source function, usually assumed to follow a Gaussian distribution. The quantity $\vec{r}^{\star}$ represents the relative distance between the emitters in the Pair Rest Frame (PRF), and $\Psi(q_{\rm{inv}},\vec{r^\star})$ denotes the two-particle wave function. 
The quantity $q_{\rm{inv}}=\sqrt{(\vec{p}_1-\vec{p}_2)^2 - (E_1-E_2)^2}$ characterizes the momentum difference of the equal-mass particle pair. In the simplest scenario, where final-state interactions (FSI) are absent, the one-dimensional correlation function is commonly parametrized by a Gaussian form:
\begin{equation}
C(q_{\rm inv}) = N \left[ 1 + \lambda \exp\left(-R_{\rm inv}^{2} q_{\rm inv}^{2}\right) \right],
\label{eq2}
\end{equation}
where $N$ is a normalization factor and $R_{\rm inv}$ is the Gaussian radius of the source in the PRF. The parameter $\lambda$ characterizes the correlation strength and can be reduced from unity by effects such as particle misidentification, long-lived resonance decays, and possible partial coherence~\cite{Wong2007,Liu2014,Wiedemann1999,Lisa:2005dd}.
For the $K_{S}^{0}\mbox{-}K_{S}^{0}$ pairs, it should be understood that the correlation function contains contributions from the underlying $K^{0}\mbox{-}K^{0}$, $\bar{K}^{0}\mbox{-}\bar{K}^{0}$, and $K^{0}\mbox{-}\bar{K}^{0}$ channels should be understood. Eq.~(\ref{eq2}) assumes a common emission source for $K^{0}$ and $\bar{K}^{0}$. Since the $K^{0}$ or $\bar{K}^{0}$ origin is not determined from the two-pion $K_{S}^{0}$ decays, the quantum statistics (QS) correlation is also present in the $K^{0}$-$\bar{K}^{0}$ fraction $\alpha(K^{0}\mbox{-}\bar{K}^{0}) = \frac{1}{2}(1-\epsilon^{2})$ of the $K_{S}^{0}\mbox{-}K_{S}^{0}$ pairs, where $\epsilon=(K^{0} - \bar{K}^{0}) / (K^{0} + \bar{K}^{0})$ is the kaon abundance asymmetry parameter \cite{Bekele:2007zza, STAR:2006ykx}.

Furthermore, these measurements enable the extraction of interaction potentials between strongly interacting particles \cite{Wang:1999bf, STAR:2015kha, ALICE:2019hdt, ALICE:2022yyh}.
Compared to pions, kaons are less affected by late-stage re-scattering, thus providing a more direct probe of the space-time structure at kinetic freeze-out \cite{PHENIX:2009ilf}.
As carriers of strange quarks, kaons offer access to the dynamics of strangeness production. 
By comparing \KKp and \KKn correlations with those of pions, we can better understand how different particle species decouple from the expanding medium.

The STAR Collaboration published measurements of the one-dimensional (1D) neutral kaon correlation function in Au+Au collisions at \snn = 200 GeV \cite{STAR:2006ykx}. The results show that the pair transverse mass ($m_{\rm T}$) dependence of the source radii for neutral kaons and charged pions follows the same power-law trend predicted by hydrodynamical models \cite{STAR:2004qya}.
Such an $m_{\rm T}$ dependence is generally
associated with collective flow, which leads to smaller homogeneity regions for particles with larger $m_{\rm T}$ and consequently decreasing femtoscopic radii.
This conclusion was later supported by PHENIX measurements of charged kaons~\cite{PHENIX:2009ilf}. ALICE measurements in Pb+Pb collisions at \(\sqrt{s_{\mathrm{NN}}}=2.76\) TeV show that the source radii for pions, kaons, and protons exhibit approximate \(m_{\mathrm{T}}\)-scaling within uncertainties, with pion radii systematically larger than kaon radii at the same \(m_{\mathrm{T}}\) \cite{ALICE:2015hvw}. This deviation can be attributed to the increasing Lorentz $\gamma$ factor in the transformation from the longitudinal co-moving system (LCMS) to the PRF as the particle mass decreases \cite{Kisiel:2014upa}.
The study of kaon source behavior in the high-baryon-density region is of particular interest, since at lower collision energies, where the baryon density is expected to be higher, associated production channels (e.g., $NN \rightarrow N\Lambda K$) become relatively more important, while pair production processes (e.g., $q\bar{q} \rightarrow s\bar{s}$, $gg\rightarrow s\bar{s}$) are relatively suppressed.
This change in production mechanisms enhances the kaon abundance asymmetry $\epsilon$, driving it toward unity at the lower collision energies~\cite{STAR:2024znc}.
Previous studies of collective flow~\cite{STAR:2021yiu,STAR:2025owm}, high-order proton number fluctuations~\cite{STAR:2021fge}, and strange hadron production~\cite{STAR:2021hyx, STAR:2024znc} all point to a dominance of hadronic interactions over partonic interactions in Au+Au collisions at \snn = 3.0-4.5 GeV.
These observations motivate further investigation of the collision dynamics and source properties in the fixed-target (FXT) energy range using femtoscopic correlations.
In this work, we report measurements of \KKp, \KKn and \ppp correlation functions in Au + Au collisions at \snn = 3.0, 3.2, 3.5, 3.9, and 4.5 GeV from STAR's Beam Energy Scan Phase II program. 

\label{sec:expt}
\vspace{12 pt}
\textit{Datasets and Particle Identifications} - The datasets used in this analysis were taken from minimum-bias Au+Au collisions at \snn = 3.0 - 4.5 GeV, conducted with a fixed-target configuration. In this configuration, a gold target with a thickness of 0.25 mm is positioned at $z \approx$ 200.7 cm away from the center of the Time Projection Chamber (TPC). The beam is steered 2 cm away from the center of the  beam pipe ~\cite{STAR:2024znc, STAR:2021yiu, STAR:2021fge, STAR:2021hyx}. To remove the background events from interactions with the beam pipe, the radial distance from the center of the target, $V_{r}$, is required to be within 2 cm, and the $z$ position of the reconstructed collision event vertex is constrained to be 198 $< V_{z} <$ 202 cm.



\begin{figure}[!t]
\centering
\centerline{\includegraphics[width=0.49\textwidth]{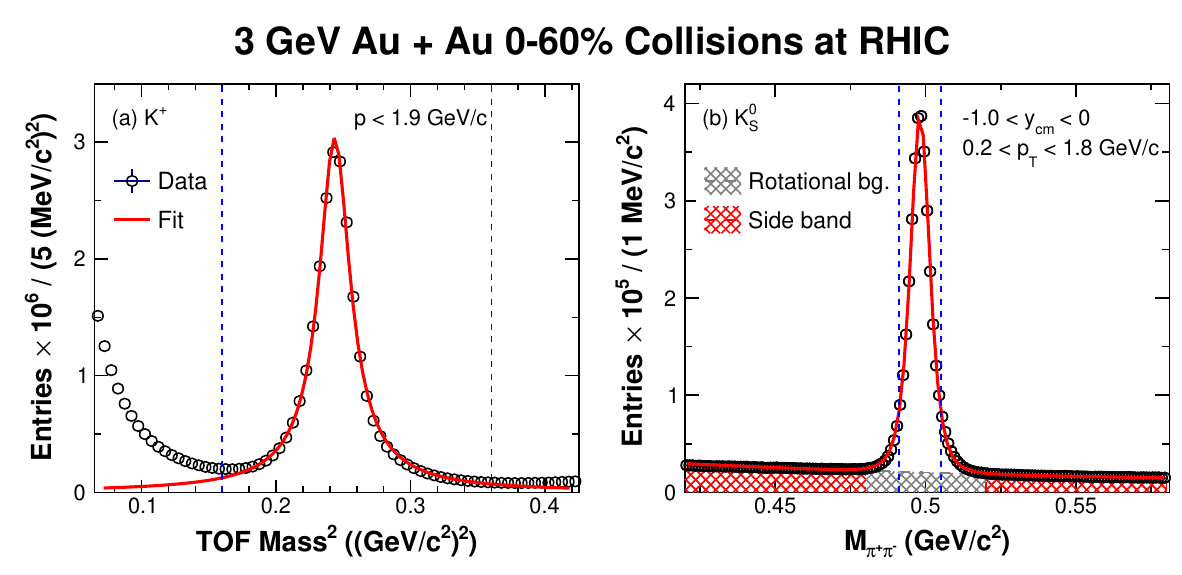}}
\caption{Particle identification for (a) $K^+$ and (b) $K^0_S$ 
in 0-60\% central Au+Au collisions at \snn = 3.0 GeV. 
TPC and TOF detectors are used to ensure a high degree of purity in the correlation analysis. 
The red curves show the fitted mass distributions. Candidates between the blue dashed lines are selected for correlation analysis.
}
\label{fig1}
\end{figure}

Charged particles detected by the TPC are identified via their average ionization energy loss ($\left<{\rm dE/dx}\right>$) in the TPC gas.
The pseudorapidity ($\eta$) coverage is -2.0 $< \eta <$ 0 at \snn = 3.0 GeV, while the inner TPC installed in 2018 extends $\eta$ coverage to -2.4 $< \eta <$ 0 at \snn = 3.2 - 4.5 GeV. 
The selected tracks are required to have at least 15 space points used in track reconstruction within the acceptance of the TPC. 
The barrel and endcap Time-of-Flight (bTOF and eTOF) detectors are used to identify $\pi^{+}$ candidates with $p > 0.55$ GeV/$c$ and $K^{+}$ candidates over the entire momentum range.
The \Kn candidates are reconstructed using the invariant-mass method via their hadronic decay channel $K_{S}^{0} \rightarrow \pi^{+} + \pi^{-}$~\cite{kfptc}. 
Daughter pions of \Kn are identified by the TPC at low momentum and by TOF at $p$ > 1.0 GeV/$c$.

Figure~\ref{fig1}(a) presents the mass squared ($M_{\rm TOF}^2$) distribution for $K^{+}$ candidates measured by bTOF, and panel (b) shows the corresponding invariant mass distribution of $\pi^{+}\pi^{-}$ pairs for $K_{S}^{0}$ reconstruction.
The combinatorial background underlying the $K_{S}^{0}$ signal is estimated using the rotation method~\cite{STAR:2024znc}. 
The $M_{\rm TOF}^2$ cut is set at $0.16 < M_{\rm TOF}^2 < 0.36$ GeV$^2/c^{4}$ for $K^{+}$ selection, while a tighter cut of $0.20 < M_{\rm TOF}^2 < 0.32$ GeV$^2/c^{4}$ is used to improve purity for the high momentum ($p >$ 1.7 and 2.0 GeV/$c$ in 3.0 and 3.2 GeV Au+Au collisions, respectively). The invariant mass is required to be $0.4911 < M_{\pi^{+}\pi^{-}} < 0.5051$ GeV/$c^2$ for \Kn.

\begin{figure*}[!htbp]
\centering
\hspace*{-1.5cm}
\includegraphics[width=0.85\textwidth]{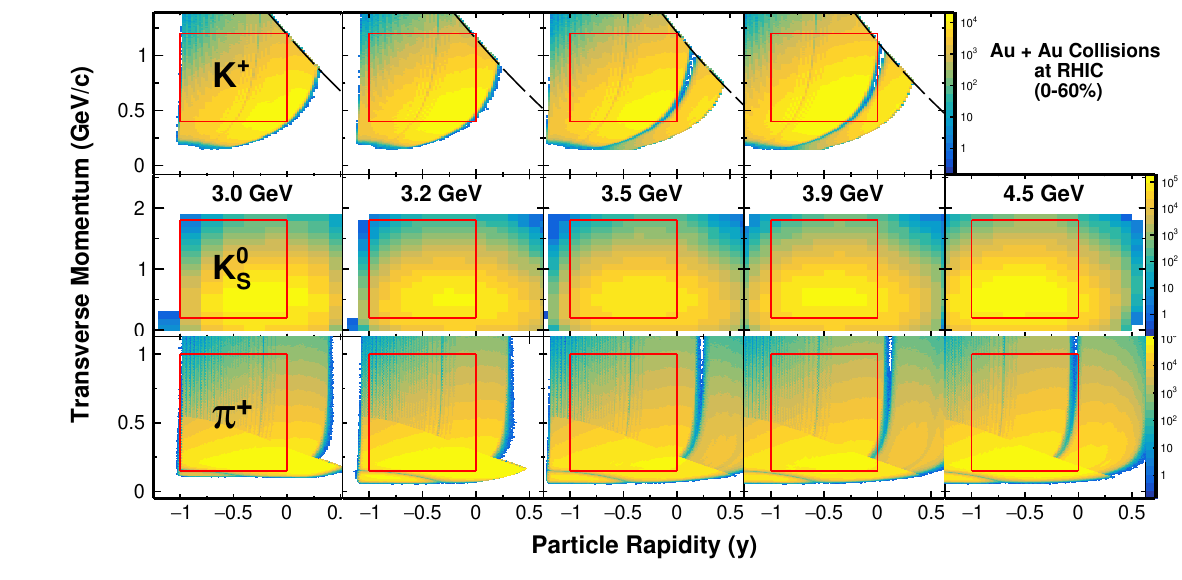}
\caption{The energy dependence of acceptance regions for $K^+$ (upper panel), $K_{S}^{0}$ (middle panel), and $\pi^{+}$ (bottom panel) is presented as a function of $p_{\rm T}$ versus $y_{c.m.}$ in Au+Au collisions at \snn = 3.0 - 4.5 GeV. Solid red boxes mark the acceptance regions used in the correlation function analysis. The top row includes long-dashed black lines indicating the momentum cuts that set upper $p_{\rm T}$ limits for charged kaon acceptance at mid-rapidity, determined by purity requirements. 
}
\label{fig2}
\end{figure*}

Figure~\ref{fig2} shows the momentum-space acceptance for selected $\pi^{+}$, $K^{+}$, and $K^{0}_{S}$ candidates as a function of transverse momentum $p_{\rm T}$ and center-of-mass rapidity $y_{\rm c.m.}$. As \snn increases, the center-of-mass frame shifts relative to the laboratory frame, reducing the TPC acceptance near mid-rapidity. The inclusion of the eTOF detector in the 3.5 and 3.9 GeV datasets extends the $K^{+}$ acceptance toward the mid-rapidity region.
Consequently, the \snn = 4.5~GeV data are not included in the $K^{+}$ femtoscopic analysis due to insufficient acceptance at mid-rapidity.

\label{sec:cf}
\vspace{12 pt}
\textit{Correlation Functions} - Experimentally, the correlation function is constructed as the ratio of correlated pairs from the same event to  uncorrelated pairs from mixed events: 
\begin{equation}
    \label{equation1}
    C(p_{1}, p_{2}) = \mathcal{N}\frac{N_{\rm{same}}(q_{\rm{inv}})}{N_{\rm{mixed}}(q_{\rm{inv}})},
\end{equation}
where \(N_{\rm same}(q_{\rm inv})\) and \(N_{\rm mix}(q_{\rm inv})\) are the \(q_{\rm inv}\) distributions obtained from the same event and mixed events, respectively, and \(\mathcal{N}\) is the normalization factor. Events are mixed within the same centrality and ($V_{\rm z}$) intervals, with 5, 15, and 50 partner events used for pions, $K^{+}$, and $K^{0}_{S}$, respectively.

The track-splitting effect, in which the ionization trail of a single particle is reconstructed as two distinct tracks, is corrected using a splitting-level technique that compares hit patterns between tracks \cite{STAR:2004qya}. Conversely, the track-merging effect, where two particle tracks are reconstructed as a single track, suppresses pairs at low $q_{\rm inv}$. This effect is mitigated by applying a pair cut based on the angular separation in detector coordinates. For \ppp pairs, an additional cut excluding the bad-octant region is applied to further suppress the merging of the tracks \cite{STAR:2004qya}. Since this cut removes approximately half of the available pairs, it is not applied to the \KKp analysis, where the statistics are more limited. For daughter particles of $K_S^0$ pairs, no such angular cut is applied, as the track-splitting and merging effects are found to be negligible.
The combinatorial background for \Kn correlations is estimated using the side-band method, in which the background correlation function is constructed from particle pairs selected in invariant-mass regions adjacent to the signal peak (0.42–0.48 and 0.52–0.58 GeV/$c^{2}$). 
Furthermore, pairs of $K_S^0$ candidates sharing a common daughter pion are rejected to eliminate spurious correlations.

The correlation functions for charged kaons and pions are fitted using the Sinyukov–Bowler method \cite{Sinyukov:1997fh}, with the Coulomb repulsion interaction evaluated using the Correlation Analysis Tool based on the Schrödinger equation \cite{CATS}. For neutral kaons, the Lednický–Lyuboshitz formalism \cite{Lednicky:1981su} is used. 
The dominant strong FSI is governed by the near-threshold s-wave resonances $f_0(980)$ and $a_0(980)$ \cite{STAR:2006ykx}, whose scattering parameters are taken from Ref.~\cite{Antonelli:2002ip}.

Systematic uncertainties are evaluated from several sources, including track selection, particle reconstruction, pair selection, background estimation, the choice of normalization and fitting, and momentum resolution effects.
For the \KKn correlations, the fitting systematic uncertainty includes the choice of the $f_0(980)$ and $a_0(980)$ resonance parameters \cite{Martin:1976vx,Achasov:2001cj,Achasov:2002ir} and the treatment of the inelastic $K^{+}K^{-} \to K^{0}\bar{K}^{0}$ channel.
For \KKp and \ppp correlations, the dominant uncertainties originate from track selection, pair selection, and the fitting range, and are quantified by varying the corresponding selection criteria. In contrast, \KKn correlations are most sensitive to uncertainties in particle reconstruction and background estimation.
A summary of the individual contributions is provided in Table~\ref{tab2}.

  \begin{table}
  \centering
  \caption{Systematic uncertainty contributions to the source radius \Rinv for \KKp, \ppp, and \KKn correlations.}
  \label{tab2}
  \begin{tabular} {cccc}
  \hline
  \hline
  Source&\KKp&\ppp&\KKn \\
  \hline
  Track selection&0.0-3.9\%&0.1-1.1\%&0.0-0.3\%\\
  ~Particle reconstruction~&N/A&N/A&0.0-21.4\%\\
  Pair selection&0.5-2.7\%&0.0-0.9\%&N/A\\
  Normalization range&N/A&N/A&0.0-1.9\%\\
  Background estimate&N/A&N/A&0.0-13.8\%\\
  Fitting&0.0-0.0\%&0.0-2.4\%&0.0-5.5\%\\
  Momentum resolution&0.7-0.8\%&N/A&0.1-0.3\%\\ \hline
  Total&~~0.7-4.0\%~~&~~0.4-2.4\%~~&~~5.5-21.4\%~~\\
  \hline \hline
  \end{tabular}
  \end{table}


\begin{figure*}[t]
\centering
\hspace*{-1.5cm}
\includegraphics[width=0.85\textwidth]{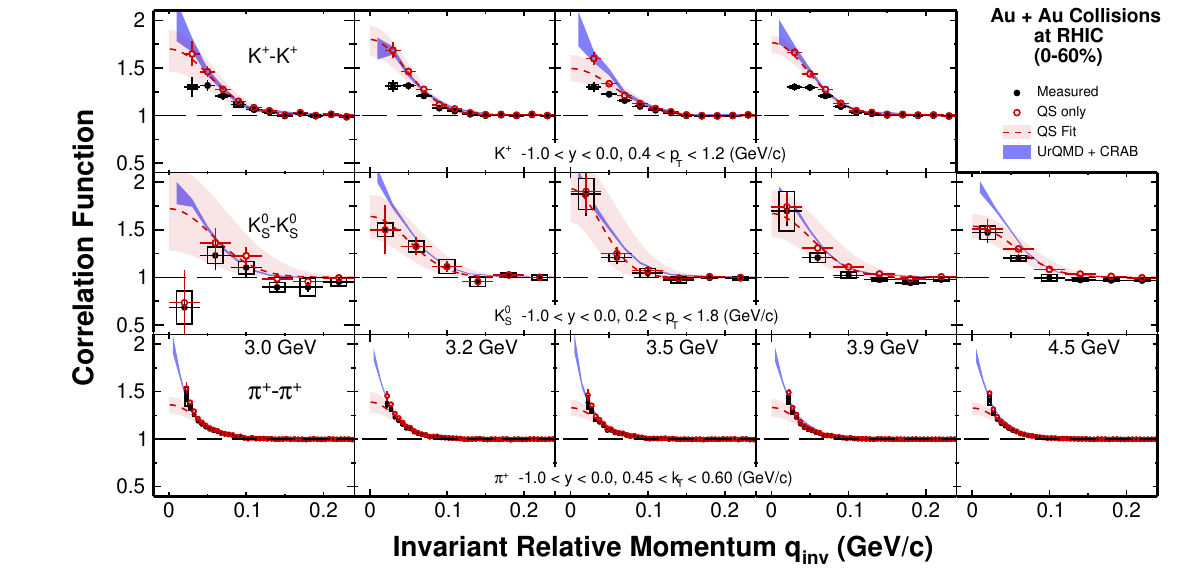}
\caption{One-dimensional correlation functions for \KKp (upper panel), \KKn (middle panel), and \ppp (bottom panel) in 0-60\% central Au+Au collisions at \snn = 3.0 - 4.5 GeV, showing their energy dependence. 
Vertical bars and open boxes indicate statistical and systematic uncertainties, respectively. 
Open circles represent correlation functions including only quantum statistics effects, with dashed lines showing Gaussian source fits. 
The blue bands display UrQMD transport model calculations~\cite{Bass:1998ca, Bleicher:1999xi} incorporating the CRAB correlation package~\cite{CRAB}. }
\label{fig3}
\end{figure*}

\label{sec:result}
\vspace{12 pt}
\textit{Results and Discussion} - Figure~\ref{fig3} shows the correlation functions in 0-60\% central Au+Au collisions. The upper, middle, and lower panels display results for \KKp, \KKn, and \ppp pairs, respectively. The  \KKp and \KKn correlations are integrated over the full range of average transverse pair momentum $k_{\rm T} = |(\vec{p}_{\rm T,1} + \vec{p}_{\rm T,2})/2|$, while the \ppp correlation is shown for the highest $k_{\rm T}$ bin.
The 4.5 GeV data are not included in the $K^+K^+$ femtoscopic analysis because the reduced mid-rapidity acceptance at this energy does not allow a reliable measurement.
After subtracting both Coulomb repulsion and other FSI, the residual correlations (open red circles) exhibit a pronounced enhancement at low $q_{\rm inv}$ due to QS.
The Ultrarelativistic Quantum Molecular Dynamics (UrQMD, v3.4 cascade mode) model~\cite{Bass:1998ca,Bleicher:1999xi} combined with the Correlation After Burner (CRAB)~\cite{CRAB} reproduces  the measured CF, where UrQMD provides the phase space information and CRAB calculates the QS and FSI effects.

\begin{figure*}[t]
\centering
\centerline{\includegraphics[width=0.63\textwidth]{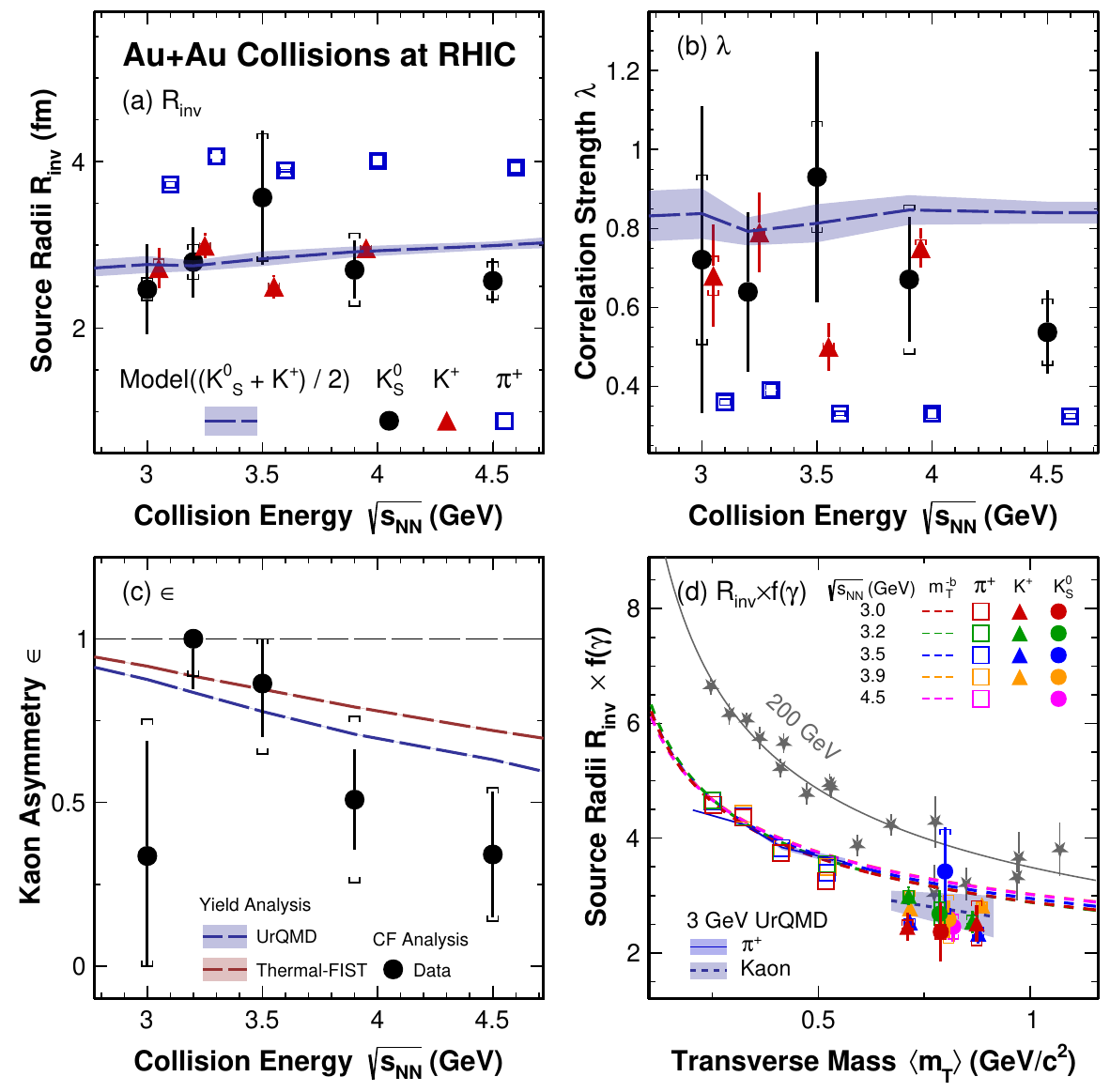}}
\caption{Energy dependence of the extracted Gaussian source parameters: (a) \Rinv and (b) $\lambda$. 
For comparison, panels (a) and (b) include one-dimensional Gaussian source parameters from \ppp correlation functions (open blue squares) and UrQMD transport model results (dashed lines). The UrQMD curves are the average of \(K^+\) and \(K^0\), obtained in cascade mode without weak decays, with events generated in the center-of-mass system and boosted to the laboratory frame; the shaded bands represent statistical uncertainties only.
The $\left<m_{\rm T}\right>$ values are: 0.78 GeV/$c^2$ for $K^{+}$ pairs; 0.80 GeV/c$^2$ for $K_{S}^{0}$ pairs; 0.52 GeV/c$^2$ for $\pi^{+}$ pairs.
In panel (c), $K^0 \mbox{-} \bar{K}^0$ asymmetry values ($\epsilon$) are presented as solid circles. The UrQMD and Thermal-FIST simulations are shown as red and blue dashed lines, respectively.
Panel (d) presents the $m_{\rm T}$ dependence of $R_{\rm{inv}}$ with the scaling factor $f(\gamma)$~\cite{Kisiel:2014upa}, where dashed lines represent $m_{\rm T}$-scaling fits to pion data at each collision energy, the gray star markers represent the 200 GeV world data~\cite{STAR:2006ykx, Heffner:2004js, Lisa:2005dd, Lisa:2008gf}, and the gray solid line represents the power-law fitting of the world data. 
UrQMD calculations are shown as blue (pions) and red (kaons) bands.}
\label{fig4}
\end{figure*}

Figure~\ref{fig4}(a) and (b) present the collision energy dependence of $R_{\rm inv}$ and $\lambda$ for pions and kaons in 0-60\% centrality. 
UrQMD model calculations, represented by the red bands, correspond to the average of \Kp and \Kn results. Neither \Rinv nor $\lambda$ exhibit significant energy dependence between 3.0 and 4.5 GeV.
The weighted average source size parameter over this energy range is \Rinv = 2.81 $\pm$ 0.06 fm. 
The $\lambda$ values for kaons are systematically higher than those for pions, which is consistent with a smaller $K^{\star}$ resonance contribution to the kaon sample.

Figure~\ref{fig4}(c) shows the collision energy dependence of the measured $K^{0}$-$\bar{K}^{0}$ abundance asymmetry $\epsilon$, which is extracted from the correlation function analyses.
Since \(\epsilon\) is mathematically bounded, asymmetric errors are used when its fitted value approaches the limit.
In scenarios where associated production dominates, $\epsilon$ is expected to be close to unity, whereas it should approach zero if pair production dominates.
Our measurements favour a decreasing trend as the collision energy increases, although the uncertainties remain large. This trend is also reproduced by the UrQMD and Thermal-FIST models based on yield analyses. 
A linear fit ($\chi^2/\mathrm{NDF}=2.1/3$, $p\approx0.55$) provides a better description than a constant fit ($\chi^2/\mathrm{NDF}=6.19/4$, $p\approx0.19$), but a constant is still allowed.
This behavior may suggest an evolution from pair production dominance toward associated production dominance with decreasing energy, which is consistent with findings from previous studies~\cite{STAR:2024znc, STAR:2021hyx}.

Figure~\ref{fig4}(d) demonstrates an approximately universal power-law decrease of \Rinv with $m_{\rm T}$ for pions and kaons. 
Since our analysis is limited to one-dimensional source sizes in the PRF, a direct comparison to the three-dimensional radii in the LCMS may be affected by trivial kinematic effects. The LCMS and PRF are related by a Lorentz boost in the out direction with the Lorentz factor $\gamma_{\rm T}=m_{\rm T}/m$. Consequently, the out radius in the PRF is increasingly affected by the boost with increasing transverse momentum. 
Therefore, following Ref.~\cite{Kisiel:2014upa}, we rescale the 1D radii by the factor $f(\gamma) = 1 / \sqrt{(\sqrt{\gamma_{\rm T}} + 2) / 3}$ to estimate the averaged LCMS radius with the leading boost-induced kinematic effect accounted.
Applying this scaling factor accounts for the leading kinematic contribution and makes the comparison between kaons and pions more meaningful, revealing a residual difference between the two particle species. This residual difference may reflect differences in their underlying source properties and emission dynamics.

For a locally thermalized source at temperature $T$, strongly expanding in both longitudinal and transverse directions, all three LCMS radii at sufficiently large $m_{\rm T}$ show approximately universal (independent of particle type) $m_{\rm T}$-dependence governed by the thermal velocity of $(T/m_{\rm T})^{1/2}$ ~\cite{Lisa:2005dd,Makhlin:1987gm,Sinyukov:1994vg}.
The LCMS source is usually approximately isotropic, so one may expect the PRF radius \Rinv to follow a similar power-law dependence. To account for the increase of the out-radius due to the Lorentz boost from LCMS to PRF, \Rinv is corrected using the empirical factor $f(\gamma_{\rm T})$ \cite{Kisiel:2014upa}: $R_{\rm inv} f(\gamma_{\rm T}) = A m_{\rm T}^{-b}$. Here $A$ is a normalization constant and $b$ is the power-law exponent, with $b \approx 0.5$ expected for a thermalized source.
For the 200 GeV world data~\cite{STAR:2006ykx, Heffner:2004js, Lisa:2005dd, Lisa:2008gf} (gray markers in Fig.~\ref{fig4}(d)), the extracted source sizes for different particle species follow a common power-law dependence with $b \sim$0.5, which is consistent with expectations for a thermalized source.
Fitting the pion data with this function yields $b$ values of 0.30 $\pm$ 0.03 (shown as colored dashed lines in the plot), which is significantly below the $b\approx0.5$ expectation for a thermalized source, and kaons do not follow the pions' power-law trend. 
However, when the first pion point is excluded from the fit, the deviation of the kaon radii from the pion $m_{\rm T}$ scaling becomes smaller, indicating that the scaling holds better at higher $m_{\rm T}$.  
Together with the observed deviation from a common $m_{\rm T}$ scaling between different particle species, may indicate that the system does not fully reach local thermodynamic equilibrium, although the evidence for such an interpretation is not strong.

Due to the limited kaon statistics, the analysis focuses on one-dimensional measurements of \Rinv for pions and kaons in Au+Au collisions at RHIC.
The power-law parameter $b$ depends on the correlation function dimensionality~\cite{STAR:2004qya}. Future studies should incorporate three-dimensional kaon correlation functions, typically analyzed in the $q_{\rm{side}}$, $q_{\rm{out}}$, and $q_{\rm{long}}$ components in the LCMS.

\label{sec:summary}
\vspace{12 pt}
\textit{Summary} - We present a systematic analysis of energy-dependent kaon-kaon correlation functions in Au+Au collisions at \snn = 3.0–4.5 GeV, measured by the STAR experiment at RHIC. Through one-dimensional correlation function fits, we extract the source size parameter \Rinv and the correlation strength $\lambda$ at each energy. Within uncertainties, both parameters show consistency between charged and neutral kaons. Compared to pions under the same conditions, kaons exhibit systematically smaller source sizes but larger $\lambda$ values, consistent with smaller kaon interaction cross sections and a smaller $K^{*}$ resonance contribution. The pion source size exhibit $m_{\rm T}$-scaling, which is characteristic of collective expansion, while the kaon results show a deviation from this scaling pattern. This may indicate incomplete equilibrium between pions and kaons in these collisions. However, the deviation becomes smaller when the pion fit excludes the lowest-$m_{\rm T}$ point.
Furthermore, the neutral-kaon asymmetry parameter $\epsilon$ favours a decreasing trend with increasing collision energy, indicating that associated production is important in the high-baryon-density region.
The energy dependence of $R_{\mathrm{inv}}$, $\lambda$, and $\epsilon$ is reasonably described by the hadronic transport model UrQMD.

\vspace{12 pt}
\textit{Acknowledgements} - We thank the RHIC Operations Group and SCDF at BNL, the NERSC Center at LBNL, and the Open Science Grid consortium for providing resources and support.  This work was supported in part by the Office of Nuclear Physics within the U.S. DOE Office of Science, the U.S. National Science Foundation, National Natural Science Foundation of China, Chinese Academy of Science, the Ministry of Science and Technology of China and the Chinese Ministry of Education, NSTC Taipei, the National Research Foundation of Korea, Czech Science Foundation and Ministry of Education, Youth and Sports of the Czech Republic, Hungarian National Research, Development and Innovation Office, New National Excellency Programme of the Hungarian Ministry of Human Capacities, Department of Atomic Energy and Department of Science and Technology of the Government of India, the National Science Centre and WUT ID-UB of Poland, German Bundesministerium f\"ur Bildung, Wissenschaft, Forschung and Technologie (BMBF), Helmholtz Association, Ministry of Education, Culture, Sports, Science, and Technology (MEXT), Japan Society for the Promotion of Science (JSPS), and Agencia Nacional de Investigacion y Desarrollo de Chile (ANID), Chile.

\normalem
\bibliography{reference}
\clearpage

\setcounter{page}{1}
\setcounter{equation}{0}
\setcounter{figure}{0}
\setcounter{table}{0}
\setcounter{section}{0}
\setcounter{footnote}{0}

\makeatletter
\title{Kaon Femtoscopy at High Baryon Density: Supplementary Material}
\global\setbox\absbox\vbox{}
\begingroup
 \renewcommand{\label}[1]{}%
 \@author@finish
 \title@column\titleblock@produce
 \suppressfloats[t]%
\endgroup
\makeatother

\section{ADDITIONAL INFORMATION ON THE Sinyukov-Bowler approach}

For identical boson pairs, the correlation function can be expressed in a simple form that accounts solely for quantum statistics (Bose-Einstein statistics).
\begin{equation}
    C(q_{\rm inv}) = N\cdot (1 + \lambda e^{-R_{\rm inv}^{2}q_{\rm inv}^{2}}),
\end{equation}
where $N$ and $\lambda$ are the normalization and correlation strength, respectively. $\lambda$ equals unity for a fully chaotic Gaussian source. Resonance decays and non-Gaussian sources can suppress or enhance the value. 

For charged meson correlations, we employ the Sinyukov-Bowler parameterization\cite{SMSinyukov:1997fh} to account for both quantum statistics and Coulomb interactions:

\begin{equation}
    C(q_{\rm inv}) = N[(1-\lambda) + K_{\rm coul}(q_{\rm inv}, R_{\rm inv})\lambda(e^{[-R_{\rm inv}^{2}q_{\rm inv}^{2}]} + 1)], 
\end{equation}

where $K_{\rm Coul}(q_{\rm inv})$ is the two-particle Coulomb wave function squared integrated over a static spherical Gaussian source.

For the neutral kaon, we use the Lednický-Lyuboshitz approach to parameterize the correlation function,
\begin{align}
    C(q_{\rm inv}) = 1 + \lambda e^{-R_{\rm inv}^{2}q_{\rm inv}^{2}} + \lambda \frac{1 - \epsilon^{2}}{2}\Bigg[ \left| \frac{f(q_{\rm inv}/2)}{R_{\rm inv}} \right| ^{2} +
    \notag
    \\ \frac{4\mathfrak{R} f(q_{\rm inv}/2) }{\sqrt{\pi}R_{\rm inv}}F_{1}(q_{\rm inv}R_{\rm inv}) - \frac{2\mathfrak{I} f(q_{\rm inv}/2) }{R_{\rm inv}}F_{2}(q_{\rm inv}R_{\rm inv})\Bigg], 
\end{align}
where $\epsilon$ is the $K^{0}$-$\bar{K}^{0}$ abundance asymmetry, $F_{1}(z) = \int_{0}^{z} dxe^{x^{2} - z^{2}} / z$, and $F_{2}(z) = (1 - e^{-z^{2}}) / z$. The $\mathfrak{R}$ and $\mathfrak{I}$ denote the real and imaginary parts, respectively. The $f(q_{\rm inv}/2)$ is the $K^{0}$($\bar{K}^{0}$) scattering amplitude, which is dominated by the near-threshold s-wave isoscalar and isovector resonances $f_{0}$(980) and $a_{0}$(980) \cite{SMSTAR:2006ykx}. 
\begin{equation}
    f(k^{*}) = \frac{f_{0}(k^{*}) + f_{1}(k^{*})}{2}
\end{equation}

where $q_{\rm inv} = 2k^{*}$, and 
\begin{equation}
    f_{I}(k^{*}) = \frac{\gamma_{I}}{m^{2}_{I} - s - i(\gamma_{I}k^{*} + \gamma_{I^{'}}k_{I^{'}})}
\end{equation}

where $I$ = 0 or 1 for $f_{0}$ or $a_{0}$, $m_{I}$ is the mass of the resonance, and $\gamma_{I}$ are the couplings of the resonances to their decay channel. Also, $s = 4(m_{K}^{2} + k^{*2})$ and $k_{I^{'}}$ denotes the momentum in the second decay channel.

In this paper, we use the resonance masses and couplings from Ref.~\cite{SMAntonelli:2002ip} (see Table~\ref{SMtab1}) and use other determinations~\cite{SMAchasov:2001cj,SMAchasov:2002ir,SMMartin:1976vx} as sources of systematic uncertainty. In addition, following the coupled-channel treatment in Ref.~\cite{SMSTAR:2006ykx}, the inelastic transition \(K^+K^-\to K^0\bar K^0\) is included and treated as a source of systematic uncertainty.

\begin{table}[h]
\centering
\caption{The $f_{0}$ and $a_{0}$ masses and coupling parameters used in the present analysis, all in GeV, from (a) Antonelli $et\ al.$ \cite{SMAntonelli:2002ip}, (b) Achasov $et\ al.$\cite{SMAchasov:2001cj}, (c) Achasov $et\ al.$\cite{SMAchasov:2002ir} and (d) Martin $et\ al.$\cite{SMMartin:1976vx}.}
\label{SMtab1}
\begin{tabular}{ccccccc}
\hline\hline
\multicolumn{1}{c}{$Ref.$} & $m_{f_{0}}$ & $\gamma_{f_{0}K\bar{K}}$ & $\gamma_{f_{0}\pi\pi}$ & $m_{a_{0}}$ & $\gamma_{a_{0}K\bar{K}}$ & $\gamma_{a_{0}\pi\eta}$ \\
\hline
\multicolumn{1}{c|}{a} & 0.973 & 2.763 & 0.5283 & 0.985 & 0.4038 & 0.3711 \\
\hline
\multicolumn{1}{c|}{b} & 0.996 & 1.305 & 0.2684 & 0.992 & 0.5555 & 0.4401 \\
\hline
\multicolumn{1}{c|}{c} & 0.996 & 1.305 & 0.2684 & 1.003 & 0.8365 & 0.4580 \\
\hline
\multicolumn{1}{c|}{d} & 0.973 & 2.763 & 0.5283 & 0.985 & 0.4038 & 0.3711 \\
\hline
\end{tabular}
\end{table}

\section{ADDITIONAL INFORMATION ON THE DETAIL OF CF FITTING}

\begin{figure*}[h]
\centering
\hspace*{-1.5cm}
\includegraphics[width=1.0\textwidth]{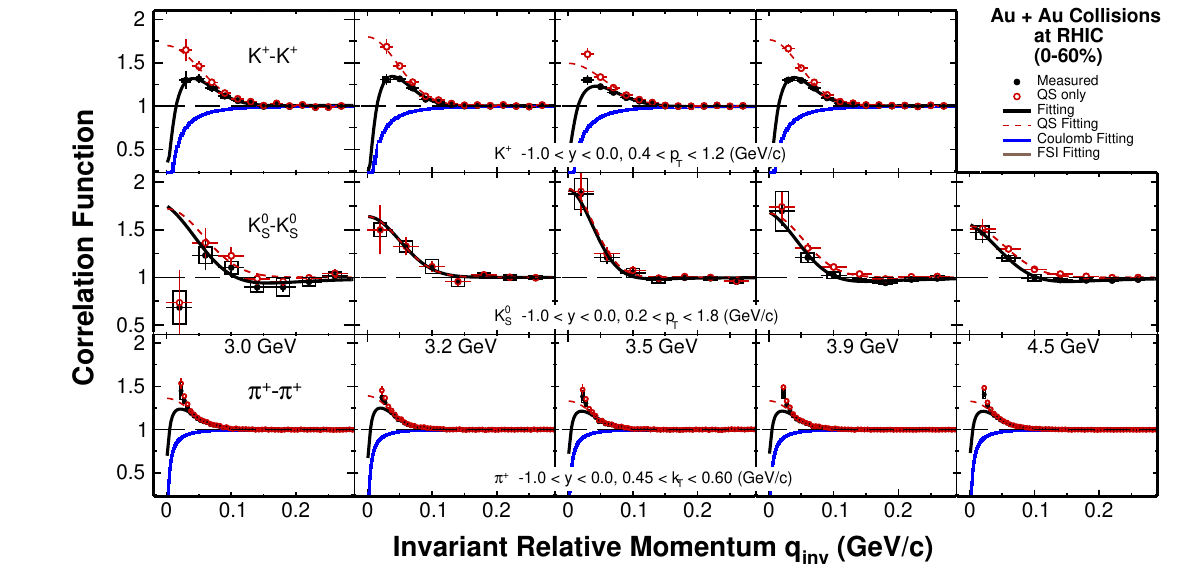}
\caption{Energy dependence of the one-dimensional correlation functions of $K^{+}-K^{+}$ (upper panel), $K^{0}_{S}-K^{0}_{S}$ (middle panel) and $\pi^{+}-\pi^{+}$ (bottom panel) from $\sqrt{s_{NN}}$ = 3.0, 3.2, 3.5, 3.9 and 4.5 GeV Au + Au collisions at 0-60 \% centrality. Vertical bars and open boxes represent the statistical and systematic uncertainties, respectively. Open circles show the correlation function with the effect of only quantum statistics. The Sinyukov-Bowler and Lednický-Lyuboshitz fitting curves are shown as black solid lines. The Coulomb components of $K^{+}$ and $\pi^{+}$ are shown as blue solid lines. The FSI components for $K_{S}^{0}$ are shown as brown solid lines. The QS components are shown as red dashed lines.}
\label{SM:fig1}
\end{figure*}

The fitting results with different components are shown in Figure~\ref{SM:fig1}. We first fit the full correlation function including all final-state interaction effects (Coulomb and strong FSI), then extract the source parameters and evaluate the quantum-statistics-only CF by subtracting the Coulomb and strong FSI contributions. The black solid lines represent the Sinyukov–Bowler and Lednick\'y--Lyuboshitz curves, which include the quantum statistics (QS), final-state interaction (FSI), and Coulomb effect components. The blue solid lines indicate the Coulomb effect for the $K^{+}-K^{+}$ and $\pi^{+}-\pi^{+}$ pairs. The brown solid lines correspond to the FSI effect in the $K_{S}^{0}-K_{S}^{0}$ pair. The red dashed lines show the QS effect for all pairs. 

\newpage
\section{ADDITIONAL INFORMATION ON THE $m_{\rm T}$ DEPENDENCE OF THE SOURCE RADIUS $R_{\rm inv}$}

\begin{figure}[h]
\centering
\hspace*{-1.5cm}
  \includegraphics[width=0.45\textwidth]      
  {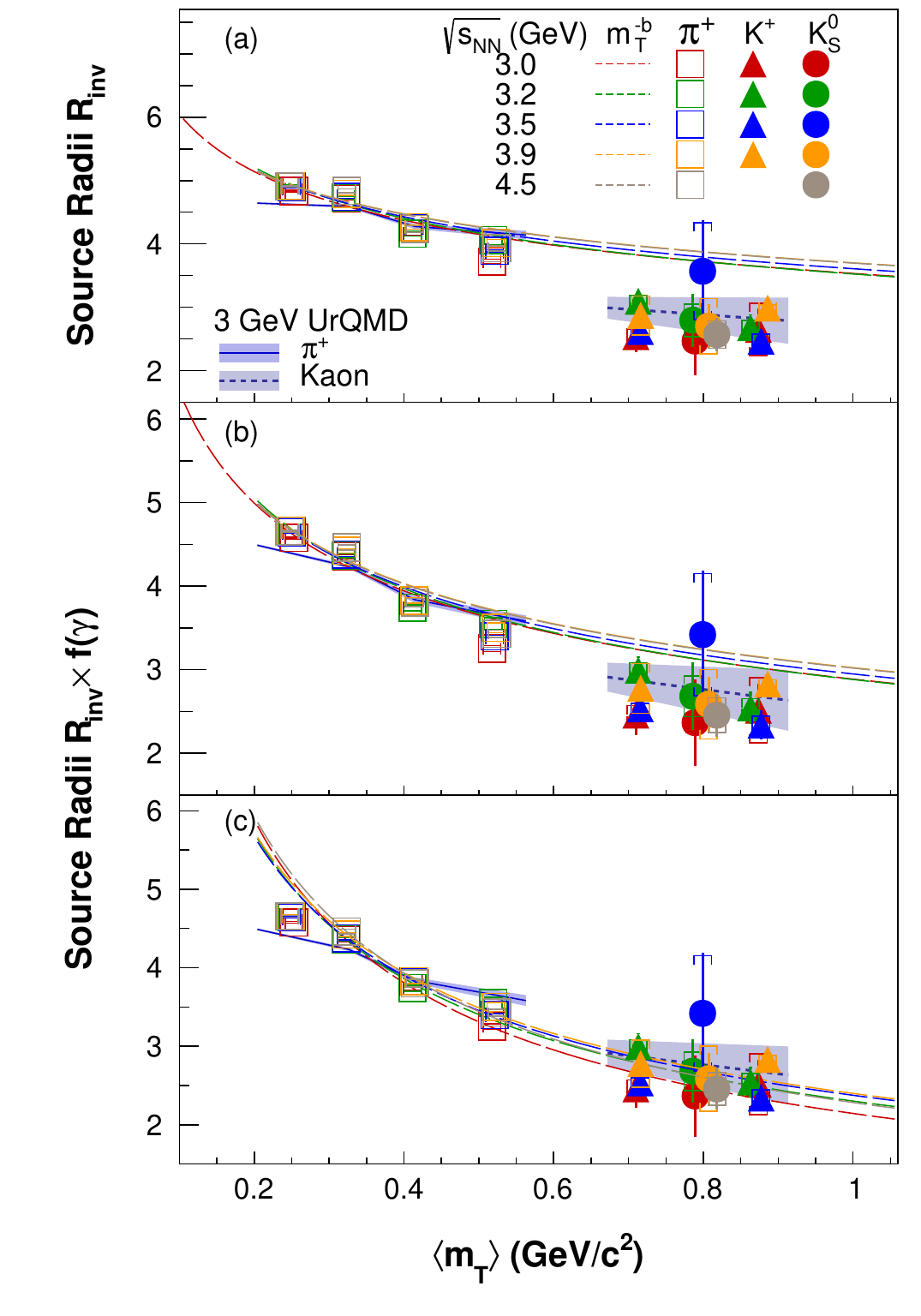}
\caption{The $\langle m_{\rm T} \rangle$ dependence of $R_{\rm{\rm inv}}$ without the scaling factor f($\gamma$) (panel (a)), with the scaling factor (panel (b)), and excluding the first point (panel (c)). Dashed lines represent $\langle m_{\rm T} \rangle$-scaling fits to pion data at each collision energy. UrQMD calculations are shown as blue (pions) and red (kaons) bands.}
\label{SM:fig2}
\end{figure}

A study has shown that, for different particle types, the existence of scaling for the three-dimensional radii in the LCMS is mutually exclusive with that for the radii in the PRF, due to straightforward kinematic reasons~\cite{SMKisiel:2014upa}. The same study also indicates that a simple scaling factor, $f(\gamma) = 1 / \sqrt{(\sqrt{\gamma_{T}} + 2) / 3}$, can restore a common effective $m_{\rm T}$ scaling behavior for pions, kaons, and protons. 
Figure \ref{SM:fig2} (a) shows the $m_{\rm T}$ dependence without this scaling factor applied, while panel (b) shows the results after the $f(\gamma_{\rm T})$ correction. The scaling factor significantly alters the deviation of kaons from the pion trend. The deviations and fit qualities for pions are provided in Tables \ref{tab_first_point_without_scale} and \ref{tab_first_point_with_scale}. 

For large $m_{\rm T}$ the source size falls as 1 / $\sqrt{m_{\rm T}}$~\cite{SMLisa:2005dd, SMMakhlin:1987gm}. In this study, the lowest pion $\langle m_{\rm T} \rangle$ is around 0.2 GeV/$c^2$, which may not be sufficiently high. Therefore, as a cross-check of the sensitivity to the fitting range, we performed an additional fit of the $m_{\rm T}$ dependence for pions excluding the first data point ($m_{\rm T} > 0.3$ GeV/$c^{2}$). The results show $b \sim 0.5$, and the kaon data follow the trend observed for pions. The two fitting range cases show a $\sim$3$\sigma$ difference. The fitting quality and the deviation of kaons from the pion trend can be found in Table \ref{tab_second_point_with_scale}. 
The fit including all available data points is retained as the nominal result, while the fit excluding the first pion point is used only as a cross-check of the fit-range dependence.

\begin{table}[h]
\centering
\caption{Fit quality of the $\langle m_{\rm T} \rangle$ dependence without the scaling factor, and deviation of kaons from the pion trend}
\label{tab_first_point_without_scale}
\begin{tabular} {cccc}
\hline \hline
$\sqrt{s_{\rm NN}}$ (GeV)& $b$ &$\chi^2$ / NDF&\makecell{deviation \\ of kaon ($\chi^{2}$)} \\
\hline
3.0&\makecell[r]{0.23$\pm$0.01 \\ $\pm$0.03}&113.57 / 2&30.55 \\
\hline
3.2&\makecell[r]{0.24$\pm$0.01 \\ $\pm$0.03}&83.84 / 2&34.76  \\
\hline
3.5&\makecell[r]{0.22$\pm$0.01 \\ $\pm$0.03}&43.55 / 2&98.35 \\
\hline
3.9&\makecell[r]{0.21$\pm$0.01 \\ $\pm$0.03}&101.86 / 2&59.03 \\
\hline
4.5&\makecell[r]{0.21$\pm$0.01 \\ $\pm$0.03}&218.04 / 2&13.74 \\
\hline
\makecell{Kaon deviations\\over all energies}&\multicolumn{ 3 }{c}{\makecell{$\chi^{2}: 236.45$\\p-value: 4.15$\times$10$^{-43}$} } \\
\hline
\end{tabular}
\end{table}

\begin{table}[h]
\centering
\caption{Fit quality of the $\langle m_{\rm T} \rangle$ dependence with the scaling factor, and deviation of kaons from the pion trend}
\label{tab_first_point_with_scale}
\begin{tabular} {cccc}
\hline \hline
$\sqrt{s_{\rm NN}}$ (GeV)& $b$ &$\chi^2$ / NDF&\makecell{deviation \\ of kaon ($\chi^{2}$)} \\
\hline
3.0&\makecell[r]{0.34$\pm$0.01 \\ $\pm$0.03}&118.59 / 2&11.75 \\
\hline
3.2&\makecell[r]{0.35$\pm$0.01 \\ $\pm$0.03}&87.69 / 2&7.40  \\
\hline
3.5&\makecell[r]{0.33$\pm$0.01 \\ $\pm$0.03}&46.30 / 2&37.95 \\
\hline
3.9&\makecell[r]{0.31$\pm$0.01 \\ $\pm$0.03}&107.33 / 2&12.06 \\
\hline
4.5&\makecell[r]{0.31$\pm$0.01 \\ $\pm$0.03}&227.88 / 2&5.26 \\
\hline
\makecell{Kaon deviations\\over all energies}&\multicolumn{ 3 }{c}{\makecell{$\chi^{2}: 74.42$\\p-value: 1.22$\times$10$^{-10}$} } \\
\hline
\end{tabular}
\end{table}

\begin{table}[h]
\centering
\caption{Fit quality for the $\langle m_{\rm T} \rangle$ dependence (excluding the first point), and deviation of kaons from the pion trend.}
\label{tab_second_point_with_scale}
\begin{tabular} {cccc}
\hline \hline
$\sqrt{s_{\rm NN}}$ (GeV)& $b$ &$\chi^2$ / NDF&\makecell{deviation \\ of kaon ($\chi^{2}$)} \\
\hline
3.0&\makecell[r]{0.63$\pm$0.03 \\ $\pm$0.04}&0.05 / 1&0.75 \\
\hline
3.2&\makecell[r]{0.56$\pm$0.03 \\ $\pm$0.05}&13.65 / 1&1.28  \\
\hline
3.5&\makecell[r]{0.54$\pm$0.03 \\ $\pm$0.04}&0.09 / 1&5.69 \\
\hline
3.9&\makecell[r]{0.54$\pm$0.03 \\ $\pm$0.04}&4.70 / 1&5.45 \\
\hline
4.5&\makecell[r]{0.59$\pm$0.02 \\ $\pm$0.05}&6.78 / 1&0.12 \\
\hline
\makecell{Kaon deviations\\over all energies}&\multicolumn{ 3 }{c}{\makecell{$\chi^{2}: 13.30$\\p-value: 0.43} } \\
\hline
\end{tabular}
\end{table}

\end{document}